\documentclass[11pt]{article}
\usepackage{fullpage,url}

\usepackage{subcaption}

\usepackage{placeins}
\usepackage{tabularx,url,amsmath}
\usepackage{amssymb}

\usepackage{listings,booktabs}
\usepackage{graphicx}
\usepackage{subcaption}
\usepackage{wrapfig}
\usepackage{hyperref}
\usepackage{fontawesome}
\usepackage{stmaryrd}
\usepackage{marvosym}
\usepackage[table]{xcolor}   
\usepackage{changepage}
\usepackage{tcolorbox}
\usepackage{enumitem}
\usepackage{xcolor}
\usepackage{tikz}
\usepackage{float}

\usepackage{amsthm}
\usepackage{booktabs}

\newtheorem{definition}{Definition}

\newcommand{\sem}[1]{\llbracket #1 \rrbracket}
\newcommand{\obs}{\mathsf{obs}}
\newcommand{\ctseq}{\textsf{ct-seq}}

\newcommand{\pub}{\mathrm{pub}}

\newcommand{\papertitle}{BRACE}
\newtcolorbox{runex}[1][]{colback=gray!6,colframe=gray!60,coltitle=black,colbacktitle=gray!25,title={#1},fonttitle=\bfseries}

\definecolor{cmt}{gray}{0.45}

\lstdefinestyle{contract}{
  basicstyle=\ttfamily\small,
  mathescape=true,
  columns=fullflexible,
  keepspaces=true,
  commentstyle=\color{cmt}\itshape,
  morecomment=[l]{//},
  breaklines=true,
  frame=single,
  framesep=6pt,
  xleftmargin=6pt,
  xrightmargin=6pt,
  aboveskip=1em,
  belowskip=1em,
}
 
\lstdefinestyle{ccode}{
  basicstyle=\ttfamily\small,
  language=C,
  columns=fullflexible,
  keepspaces=true,
  keywordstyle=\bfseries,
  commentstyle=\color{cmt}\itshape,
  frame=single,
  framesep=6pt,
  xleftmargin=6pt,
  xrightmargin=6pt,
  aboveskip=1em,
  belowskip=1em,
}

\usepackage{booktabs,tabularx,pifont,multirow}

\usepackage{tikz}
\usetikzlibrary{arrows.meta,positioning,fit,backgrounds,calc}
\usepackage[scaled=0.92]{helvet}

\definecolor{fast}{HTML}{1B7F4C}
\definecolor{bmc}{HTML}{C0581A}
\definecolor{sec}{HTML}{B3261E}
\definecolor{obs}{HTML}{1F5FA8}
\definecolor{prem}{HTML}{8A8A8A}

\definecolor{checkgreen}{RGB}{0,150,70}

\newcommand{\cmark}{\textcolor{checkgreen}{\ding{51}}}
\newcommand{\xmark}{\ding{55}}
\newcommand{\pmark}{$\circ$}

\begin{document}

\title{\papertitle: Blue/Red Agentic Confidentiality-Enforcing EDA Flow}
\author{Kathryn Adiletta, Berk Sunar, Patrick Schaumont\\
\texttt{\{kmadiletta,sunar,pschaumont\}@wpi.edu}\\
Vernam Laboratory, WPI
}

\maketitle
\begin{abstract}
Human designers typically optimize a chip for performance first, then add security while limiting the performance impact. We introduce BRACE, which automates design and verification using Blue Agents and integrates confidentiality enforcement with a Red Agent. BRACE integrates performance and security constraints through iterative refinement in an agentic flow that alternates design improvement with security evaluation. Our flow adopts a formal specification through leakage contracts, which allows a strict separation of design concerns between the designer and attacker. The leakage contracts can be chosen from a repository of existing contracts or new ones can be generated using LLM tools. A Red Agent challenges each Blue Team design candidate with a contract-derived victim-and-probe differential fast test and reports confirmed violations for revision. A candidate design is accepted when it passes the fast check, a self-composition bounded model check if it exists, and the performance metrics.

We demonstrate BRACE by synthesizing a RISC-V processor design against a constant-time contract. The Blue Team's branch predictor passes all functional tests yet is flagged by the Red Agent to leak branch outcomes. BRACE iterates the Blue Team to a passing predictor with less than 1\% CPI overhead. As a proxy for a multi-cycle instruction, BRACE finds no violation in a fixed four-cycle multiplier design, but catches two deliberately leaky variants to confirm the check. For the instruction cache, it finds that a fetch discarded after a mispredicted branch changes cache timing, and repairs it while improving performance. These results show that an autonomous Agentic flow that integrates security into the design process can design, verify, and fix confidentiality leaks, while meeting security goals and performance constraints. 

\end{abstract}

\section{Introduction: Agents Designing Silicon}

Technology firms are competing to integrate and deploy AI capabilities quickly. The field is entering a phase in which autonomous agent teams solve complex problems across diverse domains. The latest frontier is EDA toolchains driven by teams of specialized agents for specification, design, testing, optimization, and benchmarking. Recent examples include: OpenAI's first custom inference chip Jalape\~{n}o~\cite{jalapeno} where their LLMs helped design the chip.
Verkor's 1.48 GHz RISC-V CPUs \cite{theverkorteam2026designconductor20agent}, designed fully autonomously by an agent team in only 12 hours.
These examples show the value of agentic EDA flows, which report gains in speed, power, or time to market. To our knowledge, no existing EDA flow both finds and repairs a security violation. Chip security is exposed to hardware vulnerabilities such as side-channel attacks~\cite{Koc96,BDL97,KJJ99}, cache-timing~\cite{Osvik2006,Yarom2014}, and transient and speculative execution attacks~\cite{Kocher2019spectre,Lipp2018meltdown,VanSchaik2019RIDL}, and is left to be checked by human experts or semi-automated tools \textit{after} the design is complete.

What is needed is a new EDA flow that tightly integrates security into the agentic design process, checking a chip against its security requirements while it is being designed. The new flow should enable these benefits:
\begin{enumerate}[leftmargin=*, labelsep=0.5em, itemsep=3pt, parsep=0pt, topsep=1pt]
  \item \textit{Security is checked during design, not after:} A confidentiality violation is found while the design is inexpensive to change.
  \item \emph{No human identifies defects or designs repairs:} A specialized class of Agents continuously check candidate designs for security. Any violation reported is routed to Design Agents for repair.
  \item \textit{Every repair is re-verified:} The Design Agents re-verify for function and performance, and Security Agents verify candidate designs using rigorous formal methods.
  \item \textit{A complete record:} Every escalation and decision is logged, so any design decision, including security properties, can be audited or reproduced.
  \item \emph{Few human decisions:} The human supplies the design, performance and security goals and answers checkpoint questions.
\end{enumerate}

\medskip
While Agents provide powerful building blocks in realizing a reliable and secure flow, there are fundamental challenges. The design agents use LLMs that are trained on public repositories of code that potentially have security defects. Design Agents may therefore ignore or incorrectly implement countermeasures, especially under performance pressure~\cite{tol2023zeroleak}. Agents cannot be fully trusted, hence one needs to \textit{trust but verify} by connecting agents to traditional simulation and formal verification tools that \textit{link them to ground truth}. Another challenge stems from the diversity in security objectives, target architectures, and adversary capabilities encountered in secure design. It is imperative to support a flexible yet formally rigid definition of security, correctness and performance. Leakage contracts~\cite{guarnieri2021contracts}\cite{mosier2022axiomatic} provide a rigorous means to formally capture desired architectural security objectives under well defined adversarial observation models. Leakage contracts may provide a precise language Agents can use to execute and verify designs against.

\subsection{Contributions}
We make the following contributions:
\begin{enumerate}[leftmargin=*, labelsep=0.5em, itemsep=3pt, parsep=0pt, topsep=1pt]

\item \textbf{An integrated agentic EDA flow with a closed repair loop.} BRACE pits a Red Agent which is enforcing leakage contracts against a Blue Team of design and verification agents. An Orchestrator gates each stage, confirms escalations, and bounds every loop with iteration caps and stagnation detection. A stalled loop moves to an earlier agent or a stronger model before reaching a human (Section~\ref{sec:flow}). Prior agentic security tools found vulnerabilities but did not repair the design (Table~\ref{tab:related}).

\item \textbf{Leakage contracts in an agentic EDA flow.} To our knowledge, BRACE is the first framework that integrates leakage contracts~\cite{guarnieri2021contracts} \cite{mosier2022axiomatic} in an agentic EDA flow. For each module, the designer writes a contract with LLM assistance, in terms of RTL signals that names the secret, the public inputs, and the observation point. The Blue Team receives the formal definition of the contract, which is the security specification for the design and the check that the Red Agent performs (Section~\ref{sec:contract-look}).

\item \textbf{Module level contract obligations checked in two ordered tiers.} The Red Agent checks each contract~\cite{guarnieri2021contracts} with a fast victim-and-probe test, then a self-composition bounded model check~\cite{barthe2004secure}. A fast-check pass is not sufficient when a BMC test exists, and each BMC result states whether its depth supports a proof or only bounded evidence (Section~\ref{sec:self-composition-bmc}).

\item \textbf{A repair protocol: A human does not identify the defect or design the repair.} The Blue Team receives the formal definition of the contract which includes the leak class and the obligation and must  discover a solution (Section~\ref{sec:human}). The explanation is logged.

\item \textbf{Flow Enables Custom Performance Benchmarks.} The Performance Agent checks if objectives are met using benchmarks. For example, to measure the branch prediction performance it created a custom Predictor Stress Benchmark which led to an improved predictor design. (Section~\ref{sec:bp-metrics}).

\item \textbf{Three case studies with negative controls.} On a 5-stage RV32I pipeline, \papertitle\ repairs a predictor leak, finds the fixed-latency multiplier is leak-free while rejecting two seeded violations, and repairs an instruction-cache leak in one attempt. A structural argument covers the data cache (Sections~\ref{sec:case-study-bp}, \ref{sec:case-study-multiplier}, \ref{sec:case-study-icache}).

\item \textbf{Low Cost Efficient Flow.} \papertitle\ managed to autonomously implement a secure and verified 5-stage RISC-V architecture in under 24 hours at a total API cost of only \$67.73 (Section~\ref{sec:implementation_results}).

\end{enumerate}

\section{Related Work: Using Agents to Secure Silicon}
Existing agentic hardware security verification flows include vulnerability detection, human conversational interfaces, autonomous red-teaming, and closed-loop test generation.

\smallskip
\noindent
\textit{MARVEL} \cite{collini2026marvel} uses a supervisor agent to derive an SoC security policy and delegate verification to executor agents combining formal, simulation, LLM-based, and static techniques. On a known-buggy OpenTitan SoC from Hack@DATE, it found 19 genuine vulnerabilities. It detects vulnerabilities but never modifies the design.

\medskip
\noindent
\textit{VeriChat} \cite{verichat2026} pairs a retrieval-augmented, three-agent workflow with EDA tools (Icarus Verilog, Yosys, and SymbiYosys) for synthesis analysis, simulation, and formal verification. Its AES S-Box case study identifies and formally proves a secret key-leakage channel similar to our BMC tier, but as an assistant for human-supplied designs, not part of a design-changing adversarial loop.

\medskip
\noindent
\textit{TAMU}~\cite{tamu2026redteam} frames autonomous LLM agents as attackers against silicon: finding RTL vulnerabilities, injecting functional Trojans, defeating netlist obfuscation, and demonstrating real-time exploit success. It shows agents can play adversarially, but only as attackers, with no Blue Team whose designs improve in response.

\medskip
\noindent
\textit{AgentDV} \cite{goli2026agentdv} closes a single-agent functional-verification loop: agents generate RTL testbenches, measure coverage, and add stimulus to close gaps, using CSR-based checking against incorrect expected behavior. With Claude Sonnet 4.6 it reports an 80.9\% pass rate, and 88.4\% branch coverage. It most resembles our Verification Agent's coverage-closing loop, but targets test quality, not the candidate design, and ignores confidentiality.

These four frameworks detect vulnerabilities, formally confirm them, attack designs, and close a single-agent verification loop, but none combines all four. \papertitle\ differs by attacking a Blue Team's candidate design against formally specified confidentiality contracts, escalating confirmed violations under a bounded, stagnation-aware loop (Definitions~\ref{def:chain} and~\ref{def:stagnation}), and re-validating each fix through verification and performance before a further Red Agent challenge, closing the loop from discovery to a hardened design.

\begin{table}[ht!]
\centering
\caption{Recent agentic hardware-security frameworks (\cmark: supported; \pmark: partial; \xmark: not supported)}
\label{tab:related}
\footnotesize
\setlength{\tabcolsep}{14pt}
\begin{tabular}{@{}l *{7}{c}@{}}
\toprule
Capability & MARVEL\cite{collini2026marvel} & VeriChat \cite{verichat2026} & TAMU \cite{tamu2026redteam} & AgentDV  \cite{goli2026agentdv} & BRACE \\
\midrule
Multi-agent architecture & \cmark & \cmark & \pmark & \xmark & \cmark \\
Vulnerability detection  & \cmark & \cmark & \cmark & \xmark & \cmark \\
Formal basis             & \cmark & \cmark & \xmark & \xmark & \cmark \\
Red agent                & \xmark & \xmark & \cmark & \xmark & \cmark \\
Blue agent/team          & \xmark & \xmark & \xmark & \xmark & \cmark \\
Contracts                & \xmark & \pmark & \xmark & \xmark & \cmark \\
Verification loop        & \xmark & \xmark & \xmark & \cmark & \cmark \\
Design feedback loop     & \xmark & \xmark & \xmark & \pmark & \cmark \\
Post-fix re-validation   & \xmark & \xmark & \xmark & \xmark & \cmark \\
\bottomrule
\end{tabular}
\end{table}

\section{\papertitle: A Secure Agentic EDA Flow}
\label{sec:flow}

The BRACE agentic EDA flow objective is to generate implementations which are both secure by design against hardware vulnerabilities and meet specified performance goals. We pursue this objective with an adversarial framework where a generator and a discriminator improve against each other; in \papertitle\ the Blue Team builds candidate designs and the Red Agent challenges them in an iterative design loop.

\subsection{\papertitle\ Architecture}
\label{brace-architecture}
\begin{wrapfigure}[14]{r}{0.5\textwidth}
  \centering
  \vspace{-0.1in}
    \includegraphics[width=0.5\textwidth]{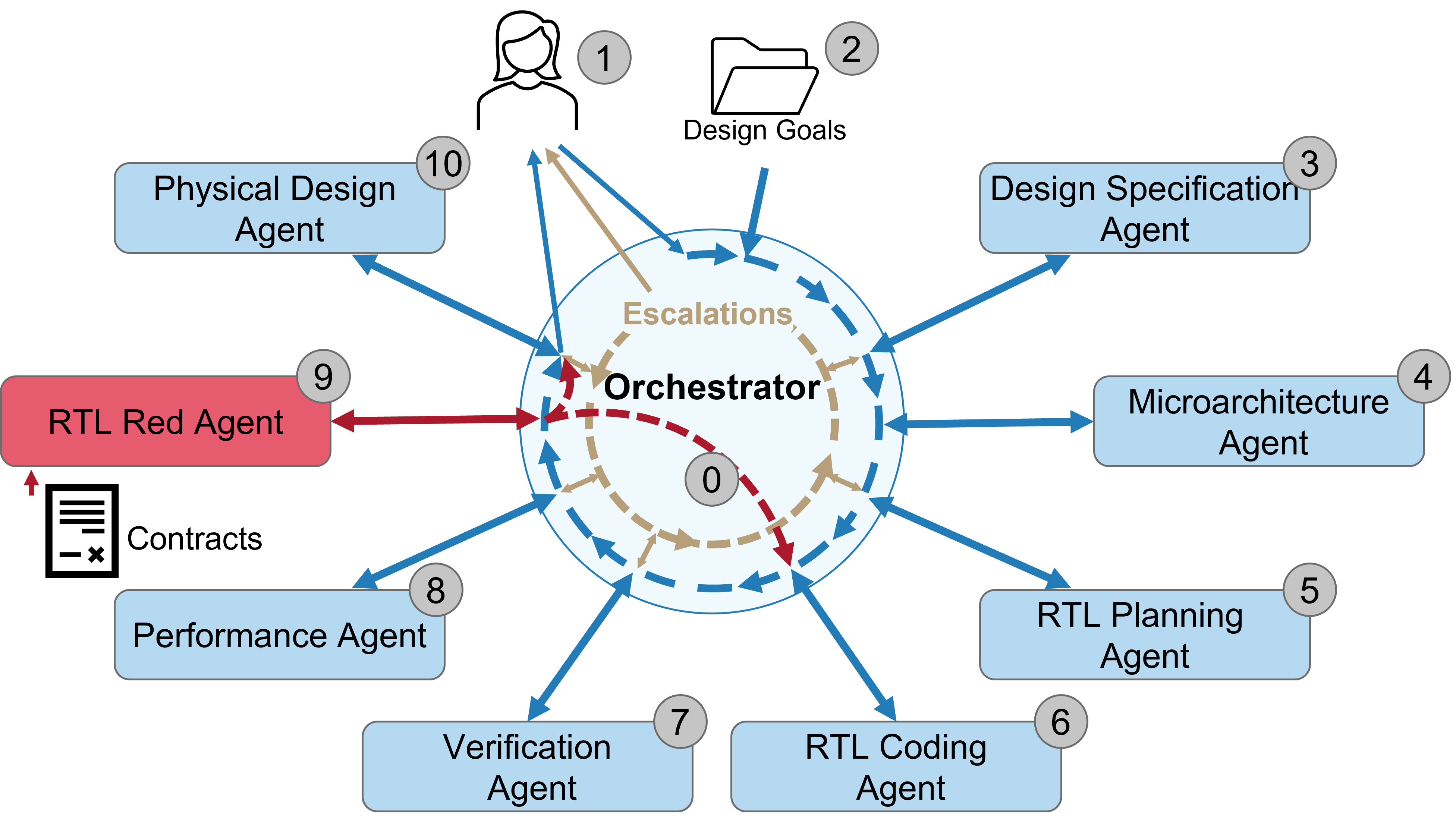}
  \caption{\label{fig:RedBlueEDA} Blue and Red Agent Hub-and-Spoke LangGraph Harness with central orchestrator.}
\end{wrapfigure}
\vspace{-0.1in}

\papertitle\ implements a team of Blue agents which perform the chip design process from specification to design, from optimization to testing, and benchmarking, with a small number of human checkpoints (Section~\ref{sec:human}). Our goal is to tightly integrate security obligations into our agentic EDA flow, with the overarching goal of achieving a future design process that can yield chips that are \textit{secure by design}. In this paper we provide a proof of concept that focuses on automated confidentiality/timing leakage prevention. 
Figure~\ref{fig:RedBlueEDA} illustrates the hub-and-spoke \textbf{agentic framework}, implemented as a LangGraph \texttt{StateGraph}. LangGraph manages control flow as a directed graph, where each node is a processing step and each edge is a transition between steps. Eight agent nodes report to a single central \textcircled{\raisebox{-0.9pt}{0}} \textbf{Orchestrator}, which is itself not a language model but a deterministic Python controller responsible for sequencing, per-stage gating, and escalation routing. Agents only interact with the Orchestrator.

\begin{wrapfigure}[41]{r}{0.4\textwidth}
  \centering
  \vspace{0.2in}
  \includegraphics[width=0.4\textwidth]{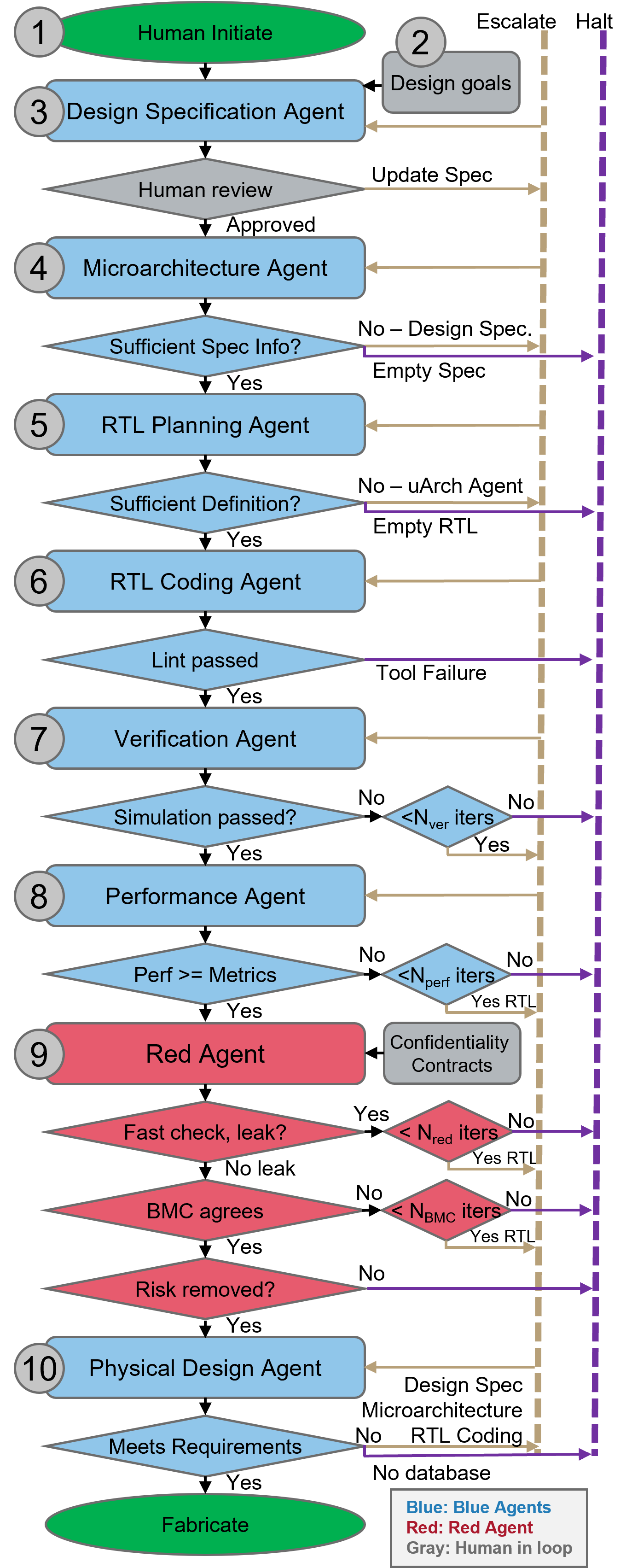}
    \caption{\label{fig:fullFlow} \papertitle\ flow, from human-specified design goals to a Blue Team candidate design challenged by the Red Agent.}
\end{wrapfigure}

\begin{definition}[Flow Order]\label{def:order}
The eight agent stages operate in a fixed order, \emph{flow order}, set by the Orchestrator: design specification, microarchitecture, RTL planning, RTL coding, verification, performance, Red Agent, then physical design (Figure~\ref{fig:fullFlow}). The Verification, Red Team, and Performance loops are bounded by  $N_{\mathrm{ver}}$, $N_{\mathrm{red}}$, and $N_{\mathrm{perf}}$ rounds, and the BMC re-escalation by $N_{\mathrm{bmc}}$. For stages $s$ and $t$, write $s$ \emph{precedes} $t$ if $s$ appears earlier than $t$ in this order. Flow order underlies both the per-stage gate (Definition~\ref{def:gate}) and the escalation chains of Section~\ref{sec:escalation}.
\end{definition}

Seven of the eight agents form the Blue design Team: the \textcircled{\raisebox{-0.9pt}{3}} Design Specification Agent, \textcircled{\raisebox{-0.9pt}{4}} Microarchitecture Agent, \textcircled{\raisebox{-0.9pt}{5}}  RTL Planning Agent, \textcircled{\raisebox{-0.9pt}{6}} RTL Coding Agent, \textcircled{\raisebox{-0.9pt}{7}} Verification Agent, \textcircled{\raisebox{-0.9pt}{8}} Performance Agent and \textcircled{\raisebox{-0.9pt}{10}} Physical Design Agent. The \textcircled{\raisebox{-0.9pt}{9}} \textbf{Red Agent} is the adversarial agent and is described separately below. In this flow, 
\begin{enumerate}
\setlength{\leftmargini}{2em}
\setlength{\labelsep}{0.5em}

\renewcommand{\labelenumi}{%
    \tikz[baseline=-0.6ex]{
        \node[circle, draw=black, fill=gray!20,
              inner sep=1.5pt] {\arabic{enumi}};
    }%
}
    \item \textbf{Human} initiates the flow and supplies the Orchestrator with a design-goal document and provides the Red Agent with confidentiality contracts.

    \item \textbf{Design-goal document} sets the intended functionality and establishes a shared understanding of the design goals and performance expectations. The Orchestrator forwards the design goal to Design Specification.

    \item \textbf{Design Specification Agent} confirms the design's functional requirements and verifies that enough information is present. The specification returns to the Orchestrator, which forwards it to Microarchitecture.

    \item \textbf{Microarchitecture Agent} describes how the design works, including the datapath shape, hazard handling, and control strategy. The approved microarchitecture is then routed to the RTL Planning Agent.

    \item \textbf{RTL Planning Agent} writes an implementation plan (one pseudocode-like specification per functional block) for the RTL Coding Agent.

    \item \textbf{RTL Coding Agent} implements the design as synthesizable RTL. The Orchestrator presents the completed design to the Verification Agent.

    \item \textbf{Verification Agent} implements a Verilator-simulated testbench, with real simulation to decide pass or fail.

    \item \textbf{Performance Agent} measures the design's CPI against a baseline and, for predictor designs, its learning retained (Section~\ref{sec:bp-metrics}). After a security repair, the Orchestrator escalates back to RTL Coding if CPI regresses by more than 15\% relative to the pre-repair design.

    \item \textbf{RTL Red Agent} examines the Blue Team's design against human-generated LLM-assisted confidentiality contracts. The Orchestrator based on Red Agent's assessment either passes the design to the physical design agent or escalates back for Blue Team repair. 

    \item \textbf{Physical Design Agent} runs all the backend tools with the verified secure design.
\end{enumerate}

The following definition formalizes the gating behavior where tools may be initialized using a verification or simulation tool, e.g. Verilator lint, Verilator simulation, or BMC.
\begin{definition}[Gate]\label{def:gate}
Let $a_s$ be the output of stage $s$ in a given run. The Orchestrator's gate is a function $g(s) \in \{\textsc{verified}, \textsc{failed}, \textsc{unverified}\}$. We have $g(s) = \textsc{failed}$ if $a_s$ is empty. Otherwise, if $s$ has a tool result, $g(s)$ follows that tool's pass/fail outcome. With no tool result, $g(s) = \textsc{unverified}$ and $a_s$ is recorded for review. A stage advances when $g(s) = \textsc{verified}$, or when $g(s) = \textsc{unverified}$ and $a_s$ is approved. A human approves the Design Specification at an interactive checkpoint; the microarchitecture and RTL plan are approved automatically by default, and the approval is logged. A failed gate halts the flow unless the discovering agent proposes a legitimate escalation (Definition~\ref{def:escalation}).
\end{definition}

A run begins with a single human-supplied design goal, passed to the Orchestrator (Definition~\ref{def:order}). Once the Design Specification is  approved at an interactive checkpoint, the Orchestrator advances to the Microarchitecture Agent.
Each confidentiality contract is human-authored, LLM-assisted, grounded in prior work on hardware-software leakage contracts~\cite{guarnieri2021contracts,mosier2022axiomatic}, and developed through direct investigation of the real RTL. A contract names a module, an observation point, and the secret. 
A contract has two parts, and only the formal part reaches the Blue Team. The formal part states the execution mode, the observer, and the safety obligation. The explanatory part records why the original design leaks and how; it stays with the Red Agent and the human. When the Red Agent confirms a violation, it sends the Blue Team the leak it observed and the formal obligation. The Red Agent does not suggest a repair. The Blue Team must work out from its own RTL what causes the leak, and what to change to repair.

The claim in this paper is that humans supply a confidentiality contract, but do not identify leaks in the design or repair the design. The Red Agent finds the defects, and the Blue Team repairs them.   
Each stage's output is hashed, versioned, and written to disk, and the gate is decided by the tool's own pass/fail result. Once a design passes functional verification, the performance gate, and confidentiality verification, it proceeds to the Physical Design Agent for synthesis and layout.
Table~\ref{tab:agents} in Appendix~\ref{app:agents} describes the role, tools, and escalation targets of every agent. In brief, Design Specification, Microarchitecture, and RTL Planning produce text, and a person or the next stage reviews their output. The other four Blue Team agents are tied to tools whose results decide the progress: RTL Coding to Verilator lint, Verification to Verilator simulation and coverage, Performance to Verilator measurement of CPI on BEEBS and CoreMark workloads, and Physical Design to Yosys, OpenSTA, OpenROAD, and OpenRCX on the sky130hd process. On a security repair, RTL Coding also checks CPI against the pre-repair design. The Red Agent runs victim-and-probe simulation and, for the predictor and multiplier contracts, SymbiYosys with Boolector. Each agent escalates to a stage upstream of it; Table~\ref{tab:escalation} lists the triggers.

\definecolor{blueteamrow}{RGB}{209,229,240}
\definecolor{redteamrow}{RGB}{248,214,214}

\subsection{\papertitle: Escalation}
\label{sec:escalation}

A flow graph built from independent agents needs a structured way to handle a failure that cannot be repaired where it is discovered. If an agent silently compensates for an upstream defect, e.g. inventing behavior to cover an ambiguous specification, the design looks complete while implementing  undesired behavior. \papertitle's hub-and-spoke architecture addresses this with escalation.

\begin{definition}[Escalation] \label{def:escalation} Escalation is a structured hand-off from the agent that discovers a problem to the agent that holds the authority to repair it.
\end{definition} 

The Orchestrator decides whether to progress the design or to escalate.
An agent that cannot resolve an issue returns three fields with its usual output: a proposed target stage, a free-text cause, and a source tag (a functional defect, a confidentiality violation, or a performance regression) so the receiving agent can frame its response. The Orchestrator validates the proposed target against the stage's escalation chain: every upstream stage plus a terminal human reviewer, obtained by walking the flow order (Definition~\ref{def:order}) backward from the requesting stage. A target outside this chain, or none, routes to a human checkpoint instead of silently failing.
Table~\ref{tab:escalation} lists \papertitle\ escalation triggers. RTL Coding may escalate as far back as Design Specification, while the Design Specification Agent, at the top of the chain, ``logs'' assumptions for human review.
\begin{wraptable}[21]{r}{0.6\textwidth}
\centering
\caption{Representative Escalation Triggers}
\label{tab:escalation}
\footnotesize
\begin{tabular}{@{}p{2cm}p{4.5cm}p{2cm}@{}}
\toprule
\textbf{Source} & \textbf{Trigger} & \textbf{Target} \\
\midrule
RTL Planning & Block module or behavior is genuinely undecidable from the microarchitecture & Microarch. \\
\addlinespace
Microarch. & Design spec. is missing or self-contradictory & Design Spec. \\
\addlinespace
RTL Coding & Required info absent from input (e.g. an already-verified component's source was not supplied) & RTL Planning \\
\addlinespace
Verification & Classified failure traced to the RTL, the microarch., or the specification & RTL Coding,  \newline Microarch.,  \newline Design Spec. \\
\addlinespace
Red Agent & Confirmed confidentiality violation & RTL Coding \\
\addlinespace
Performance & CPI regression \textgreater\ threshold & RTL Coding \\
\addlinespace
Physical Design & Violation traced to RTL structure, microarchitecture, or specification & RTL Coding, \newline  Microarch., \newline Design Spec. \\
\bottomrule
\end{tabular}
\end{wraptable}

\begin{definition}[Escalation Chain]\label{def:chain}
For a stage $s$, the escalation chain $\mathrm{Chain}(s)$ is the sequence of every stage preceding $s$, ordered nearest to farthest, followed by a terminal \textsc{human} reviewer. An escalation from $s$ proposing target $t$ is legitimate iff $t \in \mathrm{Chain}(s)$; the Orchestrator routes an illegitimate or absent target to \textsc{human}.
\end{definition}

Two mechanisms keep an escalation loop from running indefinitely. First, a bounded iteration count caps how often a loop (Verification, Red Agent, or Performance Agent to RTL Coding) may repeat before the Orchestrator halts for human review or promotion (Definition~\ref{def:model-promotion}), regardless of what the discovering agent proposed. Second, a stagnation check halts immediately, even under the cap, if a loop's two most recent iterations show the same failure, since an identical repeat is evidence that further attempts will not help.

\begin{definition}[Stagnation]\label{def:stagnation}
A bounded loop between stage $s$ and RTL Coding is \emph{stagnant} at iteration $i>1$ if the failure signature $\sigma_i$ equals $\sigma_{i-1}$ and both are non-null. Upon stagnation the Orchestrator advances to the next escalation rung or model
(Definitions~\ref{def:model-promotion} and~\ref{def:ladder}) if one remains, and
otherwise halts for human review immediately, independent of the iteration cap.
\end{definition}

\begin{definition}[Escalation Ladder]\label{def:ladder}
An escalation ladder assigns each bounded loop an ordered list of rungs, each naming the iteration from which it applies, the agent that receives the repair (the loop's own target, or a named stage further up the requester's escalation chain), and the model that agent runs on. The active rung is the last one whose iteration has been reached. Stagnation advances to the next rung instead of halting, and rungs never step back down; the loop halts for human review only when stagnation finds no rung left or the iteration cap is reached, which the ladder never extends.
\end{definition}

\noindent
\textbf{Escalating capability before escalating to a human.} A stuck loop may need human intervention, or the agent attempting the repair may only lack capability, so \papertitle\ checks the latter before halting. Each Blue Team generation agent (Design Specification, Microarchitecture, RTL Planning, and RTL Coding) runs on a default model and may be configured with a stronger escalation model.

\begin{definition}[Model Promotion]\label{def:model-promotion}
When a bounded loop would halt for human review, by its iteration cap or by stagnation, and the agent that would perform the next repair has an unused configured escalation model, the Orchestrator re-routes the repair to the same agent on the stronger model instead. 
\end{definition}
An optional per-loop escalation ladder formalized in Definition~\ref{def:ladder} generalizes this by naming, per iteration range, which agent receives the repair and on which model, even moving it upstream, without extending the iteration cap. Two halts are exempt from model escalation, a repair that eliminates a module's adaptive behavior and a security repair that fails RTL Coding's CPI check, because both are trade-off judgments, not capability failures.
The Performance Agent never proposes an escalation: its result reflects only whether a measurement completed, not whether performance is acceptable. The Orchestrator compares the metric to a baseline and, on a regression beyond a fixed threshold, escalates to RTL Coding.
Because the Performance Agent runs after verification and before the Red Agent, every security repair is measured before it is re-challenged, and that measurement becomes the accepted design's performance once the Red Agent clears it.
Together, these rules define the flow graph formalized in Definition~\ref{def:flowgraph} over the Orchestrator, the eight stages, and the human reviewer, in which every advance, escalation, and halt passes through the Orchestrator and a run is a walk from Design Specification that ends at a human or after Physical Design.

\begin{definition}[Flow Graph]\label{def:flowgraph}
Let $S = (s_1, \ldots, s_8)$ be the ordered stage set of Definition~\ref{def:order} (Flow Order), from $s_1 = $ design specification to $s_8 = $ physical design, $O$ the Orchestrator, and $H$ the terminal human reviewer. The \emph{flow graph} is a directed graph $G = (V, E)$ with vertex set
$V = \{O\} \cup S \cup \{H\}$,
and edge set $E$ the union of four families, each traversed by $O$ only under the stated condition:

\begin{enumerate}
\item \textbf{Spoke edges.} For every $s_i \in S$, edges $(O, s_i)$ and $(s_i, O)$. A stage never calls another stage directly: every advance and every escalation is realized as a path through $O$.
\item \textbf{Advance transitions.} For each $i < 8$, a transition from $s_i$ to $s_{i+1}$ through $O$, taken when $g(s_i) \in \{\textsc{verified}, \textsc{unverified}\}$.
\item \textbf{Escalation transitions.} For $s_i \in S$ and $t \in \mathrm{Chain}(s_i)$, a transition from $s_i$ to $t$ through $O$, taken when $g(s_i) = \textsc{failed}$ and the agent at $s_i$ proposes $t$.
\item \textbf{Halt edges.} For every $s_i \in S$, an edge $(s_i, H)$, traversed when (a)~$g(s_i) = \textsc{failed}$ and no proposed target lies in $\mathrm{Chain}(s_i)$, or (b)~the loop between $s_i$ and RTL coding is stagnant at the current iteration (Definition~\ref{def:stagnation}) with no escalation rung or model remaining, or (c)~that loop's iteration cap is reached.
\end{enumerate}

A single pipeline run is a walk in $G$ beginning at $s_1$ and ending at either $H$ or the vertex reached after $s_8$.
\end{definition}

\subsection{\papertitle: The Red Agent Loop}
The Orchestrator promotes the Blue Team's verified design to the Red Agent which checks it for confidentiality violations using a set of human-supplied machine-readable \textit{confidentiality contracts}, one per hardware module under study (e.g.\ the branch predictor, a multi-cycle instruction (mul), the data cache, the instruction cache). Each contract specifies an execution mode, an observer model (what an attacker can observe per instruction), a safety obligation the implementation must satisfy, and its own violation type. Because each contract declares its own verification method and classification scheme, the Red Agent calls no LLM: it runs the declared method as ground truth and reports the result.

The Red Agent does not invent attacks. It is a deterministic executor that enumerates the constructions a contract admits for the module under test and reports the outcome. The creative step, deciding which module deserves a contract and where to observe it, stays with the human who authors the contract. \papertitle\ builds on research~\cite{guarnieri2021contracts, mosier2022axiomatic} that formalizes confidentiality contract generation, and uses an LLM to turn the result into human-readable form for the Red Agent; those details are beyond the scope of this paper.

The Red Agent's value is that it iteratively challenges a Blue Team design candidate against the contract, adversarially working towards a design free of confidentiality leaks. Section~\ref{sec:case-study-bp} shows a challenge and a Blue Team iteration toward a leak free design. A generative Red Agent, one that proposes improvements to a contract that the original contract did not anticipate, is future work.

\medskip
\noindent
\textbf{Single vs. Multiple Red Agents.} Our framework features a single Red Agent; it runs the check each contract declares and a single Red Agent can enforce multiple contracts just by processing them in order. The BRACE design can be extended to run with multiple Red Agents 
for parallel exploration of alternative design checks and repairs. For this the framework would need to keep track of parallel design branches maintaining history of escalations, stagnation detection, and model promotion.

\subsection{Red Agent Confidentiality Testing}
\label{sec:red_agent_testing}

Red Agent confidentiality testing proceeds in two tiers: a fast, contract-specific check then, whenever the fast check reports no violation, a harness exists for a bounded model check (BMC).
When the checks disagree, i.e. the fast check accepts a repair while BMC finds a counterexample, the Orchestrator re-escalates automatically. The target depends on one observable fact: whether the last repair changed the module the BMC tier checks. The first disagreement returns to RTL Coding. If that repair left the module unchanged, RTL Coding receives the counterexample again, with the statement that the leak lies in that module. Otherwise, since RTL-level repairs have not closed the channel, the escalation moves to the Microarchitecture Agent with the contract's formal specification. After three automatic re-escalations the result is reported to the human. A confirmed violation returns to the Orchestrator through the same agent escalation mechanism, which by default routes it to RTL Coding; if RTL Coding finds the cause further upstream, it escalates.
On every escalation, the Red Agent hands the Orchestrator an \texttt{escalate\_to} target and writes the escalation and its evidence to a persistent log for further analysis. Every other agent's gates, escalations, halts, and every CPI measurement are logged.

\providecommand{\ctp}{\textsf{ctp}}

\subsection{Leakage and What \papertitle\ Checks}
\label{sec:contract-look}
A \emph{leakage contract} is an ISA-level specification of what a program may leak through
microarchitectural side channels~\cite{guarnieri2021contracts}. An \emph{execution clause}
fixes which instructions are traced, and an \emph{observation clause} fixes what an
attacker learns from each. In the constant-time observer mode, ct-seq, the execution
clause seq traces only the architectural path, with no speculation, and the observation
clause ct exposes the following, written for a generic ISA:

\medskip
\begin{center}
\footnotesize
\begin{tabular}{@{}l l l@{}}
\toprule
\textbf{Instruction} & \textbf{Observation} $\obs(\cdot,\sigma)$ & \textbf{Attacker learns} \\\midrule
$\texttt{load } r,[a]$    & $\sem{a}\sigma$      & (address) \\
$\texttt{store } [a],r$   & $\sem{a}\sigma$      & (address) \\
$\texttt{beqz } r,\ell$   & $\sem{r}\sigma = 0$  & (branch outcome) \\
$\texttt{jmp } r$         & $\sem{r}\sigma$      & (indirect target) \\
arithmetic, moves, \ldots & $\varepsilon$        & (nothing) \\
\bottomrule
\end{tabular}
\end{center}
\medskip

\noindent
Here $\sigma$ is the program's starting state and $\sem{a}\sigma$ is the value of $a$ in
that state. The contract trace $\sem{p}_{\ctseq}(\sigma)$ is the sequence of these
observations when $p$ runs from $\sigma$, and $\sigma_1 =_{\pub} \sigma_2$ means
two states agree on all public data and may differ in secrets.

A contract divides responsibility. Software must keep secrets out of the trace:
\[
\sigma_1 =_{\pub} \sigma_2 \Rightarrow \sem{p}_{\ctseq}(\sigma_1) = \sem{p}_{\ctseq}(\sigma_2).
\]
Hardware must leak nothing beyond the trace: runs with equal traces cannot be
distinguished through the microarchitecture,
\begin{equation}
\sem{p}_{\ctseq}(\sigma_1) = \sem{p}_{\ctseq}(\sigma_2) \;\Rightarrow\;
\sem{p}_{\mu}(\sigma_1) = \sem{p}_{\mu}(\sigma_2),
\label{eq:hw-obligation}
\end{equation}
where $\sem{p}_{\mu}$ is everything the attacker can measure. 

\medskip
\papertitle\ checks only the hardware side obligation. The Red Agent runs test programs to stimulate the
hardware; showing that a deployed program keeps its secrets out of the trace requires
other means (Section~\ref{sec:scope}). Two consequences of~\eqref{eq:hw-obligation} drive
the case studies: whatever the observation clause maps to $\varepsilon$, such as
arithmetic operands, must not affect anything the attacker measures, and, because
\textsf{seq} traces only the architectural path, any effect a squashed instruction leaves
behind must be determined by the trace alone.

\medskip
\noindent
\textbf{Threat model.} We assume an attacker runs code on the same core as the victim and shares its branch predictor and caches. In our application, the attacker measures timing only: the cycle on which instructions retire, whether its own branches mispredict, and whether a fetch hits or misses, with no physical access. This observer is a choice for our case studies, and all of the contracts we evaluate are timing contracts. However, \papertitle\ is not limited to timing. A different observer would change the obligation a human writes and the checks that test it. As long as the observer can be modeled on RTL signals, the loop that gates, escalates, and repairs stays the same. Our core has no privilege levels and a single address space, so we model the victim and attacker as code regions distinguished by program counter (Section~\ref{sec:scope}); \papertitle\ does not require this, and on a core with privilege levels or address-space identifiers the attacker region would be defined by those instead.

\medskip
\noindent
\textbf{From the contract to local obligations.} Proving~\eqref{eq:hw-obligation} for a
whole processor is the problem LeaVe addresses~\cite{wang2023specverify}. \papertitle\
checks something narrower. For each module under study, a human writes a \emph{local
obligation} naming a module $M$, its public inputs $P$, a secret $S$, and an
observation point $O$. $M$ satisfies it iff, for every two input sequences
$\iota_1,\iota_2$ that agree on $P$ and differ only in $S$, the observation is the same
on every cycle $t$:
\begin{equation}
\iota_1 =_{P} \iota_2 \;\Rightarrow\; \forall t.\; O_t(M,\iota_1) = O_t(M,\iota_2).
\label{eq:local-obligation}
\end{equation}
This is a non-interference property of $M$.

\begin{figure}[hb!]
  \centering
  \resizebox{0.75\columnwidth}{!}{%
  \begin{tikzpicture}[
    font=\scriptsize,
    >={Stealth[length=1.4mm]},
    stage/.style={draw, minimum width=1.05cm, minimum height=0.55cm, fill=gray!8, font=\footnotesize},
    unit/.style={draw, rounded corners=1.5pt, minimum width=1.25cm, minimum height=0.55cm, fill=white, font=\footnotesize, inner sep=2pt},
    premise/.style={unit, draw=prem, fill=prem!12, text=prem!60!black, dash pattern=on 1pt off 1pt},
    F/.style={circle, fill=fast, text=white, font=\bfseries\tiny, inner sep=0.6pt},
    bmcbox/.style={draw=bmc, thick, dash pattern=on 2.5pt off 1.5pt, rounded corners=3pt, inner sep=3pt},
    lbl/.style={font=\tiny\bfseries, text=bmc, fill=white, inner sep=1pt},
    note/.style={font=\scriptsize, align=left, inner sep=1pt},
  ]
\foreach \n/\x in {IF/0, ID/1.6, EX/3.2, MEM/4.8, WB/6.4}
  \node[stage] (\n) at (\x,0) {\n};
\foreach \a/\b in {IF/ID, ID/EX, EX/MEM, MEM/WB} \draw[->] (\a) -- (\b);

\node[unit, align=center] (BP) at (0,1.45) {BP\\{\tiny (see Section~\ref{sec:case-study-bp})}};
\node[F] at (BP.north east) {F};
\draw[->] (BP) -- (IF);
\draw[->] (MEM.north) -- (4.8,2.25) -| node[pos=0.25, above, font=\tiny]{update (branch resolves in MEM)} (BP.north);
\node[note, anchor=west] at (0.95,1.45)
  {\textcolor{sec}{S: victim's update direction}\\
   \textcolor{obs}{O: other PCs' predictions}\\
   {P: Victim's PC, other BP lookups}};

\node[unit, align=center] (MUL) at (3.2,-1.1) {Mult\\{\tiny (see Section~\ref{sec:case-study-multiplier})}};
\node[F] at (MUL.north east) {F};
\draw[<->] (EX) -- (MUL);
\draw[->, obs, densely dotted] (MUL.west) -| ([xshift=2.5mm]IF.south);
\draw[->, obs, densely dotted] (MUL.west) -| (ID.south);
\node[note, anchor=north, align=left] (mulnote) at (3.45,-1.6)
  {\textcolor{sec}{S: operands}\\
   \textcolor{obs}{O: done cycle,} \textcolor{obs}{stall, flush, fetch addr}\\
   {P: program, other state}};

\node[unit, align=center] (IC) at (0,-3.05) {I\$\\{\tiny (see Section~\ref{sec:case-study-icache})}};
\node[F] at (IC.north east) {F};
\draw[<->] ([xshift=-2.5mm]IC.north) -- ([xshift=-2.5mm]IF.south);
\node[note, anchor=north west] at (-0.62,-3.4)
  {\textcolor{sec}{S: wrong-path fetch address}\\
   \textcolor{obs}{O: arch.\ fetch hit/miss}\\
   {P: Arch Instruction Sequence}};

\node[premise, align=center] (DC) at (4.8,-3.05) {D\$\\{\tiny (see Section~\ref{sec:case-study-icache})}};
\draw[<->, prem] (DC) -- (MEM);
\node[note, anchor=north west, text=prem!60!black] at (4.18,-3.4)
  {Premise: branches resolve\\ in MEM, so no wrong-path\\ access reaches the D\$\\ (structural check only)};
\begin{scope}[on background layer]
  \node[bmcbox] (sBP) [fit=(BP)] {};
  \node[bmcbox, inner sep=2.5pt] (sMUL) [fit=(MUL)] {};
  \node[bmcbox, inner sep=5pt] (sPIPE) [fit=(IF)(WB)(mulnote)] {};
\end{scope}
\node[lbl, anchor=west] at ([xshift=3pt]sPIPE.north west) {BMC: pipeline};

\node[F] (l1) at (-0.45,-4.8) {F};
\node[anchor=west] (l2) at (l1.east) {fast check};
\draw[bmc, thick, dash pattern=on 2.5pt off 1.5pt, rounded corners=1.5pt] ([xshift=6pt,yshift=-3pt]l2.east) rectangle ++(0.35,0.2) coordinate (l3);
\node[anchor=west] (l4) at ([yshift=-0.1cm]l3) {BMC scope};
\node[anchor=west, text=sec] (l5) at ([xshift=4pt]l4.east) {S: secret};
\node[anchor=west, text=obs] (l6) at ([xshift=4pt]l5.east) {O: observed};
\node[anchor=west, align=left] (17) at ([xshift=4pt]l6.east) {P: public\\\phantom{P: }input};
\end{tikzpicture}
  }
  \caption{Local obligations checked on modules \textit{M}: BP, Mult, I\$, D\$ by the Red Agent (the 5-stage pipeline is representative, \papertitle\ can be applied to any architecture)}
  \label{fig:obligations}
\end{figure}
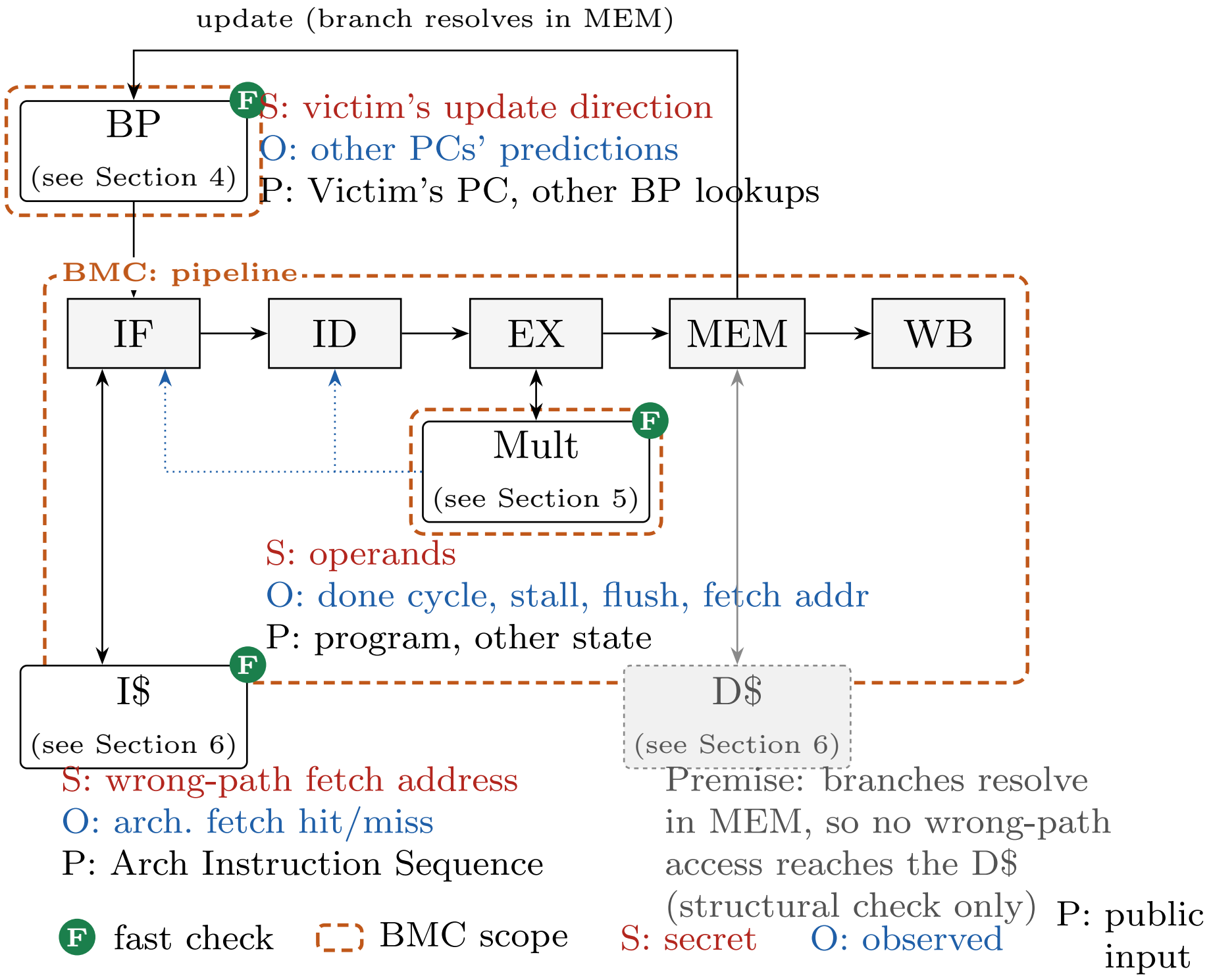

\medskip
\noindent
\textbf{Local obligations in our Case Studies.}
Figure~\ref{fig:obligations} shows the modules $M$, secrets, and observation points, and each obligation as it relates to~\eqref{eq:hw-obligation} as explained below.

\medskip
\noindent
\textbf{Multiplier.} Under \textsf{ct} a multiplier exposes $\varepsilon$, so two runs that
differ only in multiplier operands have equal traces and~\eqref{eq:hw-obligation} requires
equal timing, as the RISC-V Zkt contract does~\cite{riscv_zkt}. The local obligation
is~\eqref{eq:hw-obligation} restricted to such pairs of runs, with the attacker observing
when each instruction retires. As in LeaVe~\cite{wang2023specverify} this is a necessary
condition for \ctseq. We check it on the pipeline as well as the unit, since the stall
and release logic around a constant-time unit can still depend on the product.

\medskip
\noindent
\textbf{Branch predictor.} \ctseq\ discloses every branch outcome. This permits a
predictor through which one branch learns another's direction, relying on the software
obligation to keep secrets out of branch conditions. The predictor contract, \ctp, is
deliberately stronger: it protects code that does branch on a secret from an attacker who
can time only its own instructions, the setting of
BranchScope~\cite{evtyushkin2018branchscope}. \ctp\ keeps \textsf{seq} and \textsf{ct} but
projects both sides of~\eqref{eq:hw-obligation} onto an attacker region $A$, a set of
program counters, so the contract trace keeps only observations of instructions in $A$ and
$\sem{p}_{\mu}$ keeps only what they can measure. A victim branch outside $A$ then
contributes nothing to the trace, so its direction must not reach anything $A$ measures.
The local obligation checks the predictor's share: the prediction returned for any PC
other than the victim's is independent of the victim's direction. It does not cover the
victim's own misprediction penalty. Hence an attacker who can time the victim directly is
outside \ctp. On the software side \ctp\ asks less than \ctseq: every \ctseq-safe program
is also \ctp-safe, and \ctp\ also protects programs that branch on a secret.

\medskip
\noindent
\textbf{Instruction and data caches.} Under \textsf{seq} a squashed fetch contributes
nothing to the trace, and on our core a wrong-path fetch address is a function of public
state. Hence \ctseq\ alone does not make a line evicted by a squashed fetch a violation. We
check a stronger local condition: treating the squashed fetch address as the secret, the
hit-or-miss outcome of every architectural fetch must be independent of it. A cache
meeting it carries nothing out of a squashed fetch whatever determines wrong-path
addresses, so its obligation stays independent of the predictor's and of any later
speculation source, such as an indirect-target predictor. The data cache needs no two-run
check: branches resolve in MEM, the stage that accesses it, so no squashed instruction
reaches it, and the Red Agent checks that premise on the RTL.

\medskip
\noindent
Writing an obligation decides where the check looks: the human has already judged that
$M$ deserves examination and chosen $S$ and $O$. The flow adds the concrete violating
execution, the repair, and its re-verification.
\subsection{Bounded Model Checking: Confidentiality}
\label{sec:self-composition-bmc}

Functional verification checks one execution at a time, but an obligation compares two executions that differ only in a secret, a 2-safety property~\cite{clarkson2010hyperproperties} that no single execution can establish or refute. The fast check therefore gives only test evidence, because it covers just the executions it runs. A clean result from the fast check infers that none of those \textit{particular} runs showed a difference. To mitigate this, we follow every clean fast check with bounded model checking (BMC). This check searches every input sequence up to a fixed depth $k$ for a pair of runs that differ only in the secret and still break the obligation. A clean BMC result establishes the obligation up to depth $k$. Formal verification can suffer from state explosion, so BRACE applies BMC to one module at a time, such as the predictor table, or for the multiplier to the pipeline around it (in our case, the predictor table or the multiplier, and not to the whole processor). Each harness stays small enough to finish quickly, e.g. 18 seconds at depth 8 for the tagged predictor (Section~\ref{sec:bp-metrics}).

\begin{wrapfigure}{r}{0.5\textwidth}
  \begin{center}
    \includegraphics[width=0.5\textwidth]{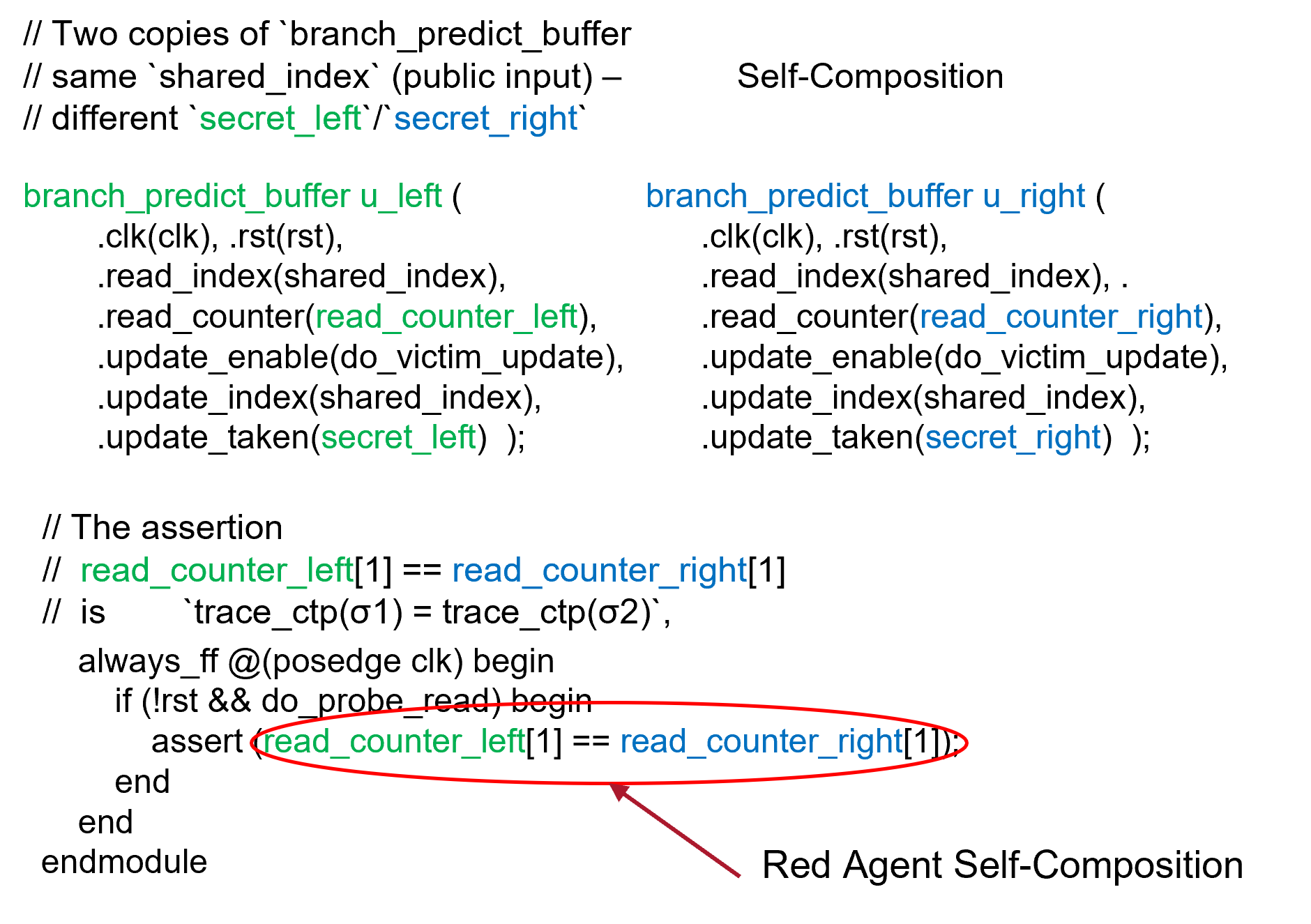}
  \caption{\label{fig:self-composition} Self-composition for BMC validation of the
  untagged branch predictor: two copies share a free index and differ only in the
  secret update direction.}
  \end{center}
\end{wrapfigure}

The Red Agent checks each obligation in two tiers. The fast check is a differential test in simulation. It runs the fixed victim-and-probe construction stated in the obligation, training the victim four times and placing the probe at each distance (64, 128, 256, 512, and 1,024 bytes), once per secret value, and compares the observation $O$. A difference is a violation observed directly in RTL. Agreement is only test evidence, since the check covers only the executions it runs.
The second tier reduces the obligation to an ordinary safety property by
\emph{self-composition}~\cite{barthe2004secure}. The harness instantiates two copies of
$M$, drives both with identical public inputs, gives each copy its own unconstrained
secret, and asserts on every cycle that the two observations are equal. Figure \ref{fig:self-composition} shows example code implementing the check on an untagged branch predictor. Writing
$\mathrm{trace}$ for the sequence of observations $O_t$, the asserted property
is~\eqref{eq:local-obligation} in the form
\begin{equation}
\sigma_1 =_{\pub} \sigma_2 \implies
\mathrm{trace}(\sigma_1) = \mathrm{trace}(\sigma_2).
\label{eq:noninterference}
\end{equation}
A bounded model checker, such as SymbiYosys with the Boolector satisfiability modulo theories (SMT) solver, then searches every pair of secrets and every public input sequence of up to $k$ cycles for one that breaks the assertion. Because a module-level harness leaves public inputs unconstrained, the search covers every environment the pipeline could present to $M$.

Three properties of the result matter for the case studies:
\begin{itemize}[leftmargin=1.2em, labelsep=0.4em, itemsep=3pt, parsep=0pt, topsep=3pt]
\item \emph{The check is bounded.} It examines every input, but only for the first $k$
cycles after reset, so a pass shows only that no violation appears within $k$ cycles. It is
a proof only with an argument that $k$ covers every behavior that could expose the secret,
for example that $k$ cycles suffice to saturate a 2-bit counter
(Section~\ref{sec:case-study-bp}) or to retire a four-cycle multiply and its dependent
instruction (Section~\ref{sec:case-study-multiplier}). We state that argument with each
result; otherwise a pass is bounded evidence.
\item
\emph{The tiers are ordered.} A fast-check violation escalates without BMC, since the
leak is already observed. A fast-check pass is never accepted where a BMC harness
exists: BMC confirms it or returns a counterexample.
\item
\emph{Not every result rests on BMC.} BMC checks the branch predictor and the multiplier,
and only the fast check covers the instruction cache. The data cache relies on a
structural argument: branches resolve in MEM, the stage that accesses it, so no squashed
instruction reaches it. Structural results are recorded separately from BMC passes,
including when a repair removes the module a harness composes; then a human confirms the
removal was deliberate and the Orchestrator records it as structural.
\end{itemize}

\subsection{Checking Designs Against Contracts}
\label{sec:checking-tools}

Since contracts were introduced~\cite{guarnieri2021contracts}, several tools have asked
whether a processor satisfies a stated contract.

\smallskip
\noindent
\textbf{Black-box testing.} Revizor~\cite{oleksenko2022revizor} tests commercial CPUs against speculation contracts without access to the design. It groups inputs that the contract says an attacker cannot tell apart and reports a violation when two inputs in one group produce different hardware observations. Our fast check applies the same idea to one module, with a fixed construction in place of random programs.

\smallskip
\noindent
\textbf{RTL verification.} LeaVe~\cite{wang2023specverify} was the first tool to check an RTL processor design against a leakage contract, proving the result by unbounded symbolic verification. It is the closest work to our BMC tier and stronger in scope: it
verifies a whole processor against an ISA-level contract.

\smallskip
\noindent
\textbf{Contract synthesis.} Writing a contract that is both sound and precise is difficult. Mohr et al.~\cite{mohr2024synthesizing} synthesize contracts from generated tests, and LeaSyn~\cite{wang2025leasyn} alternates between making the contract as precise as the observed leaks allow and verifying that it remains sound for the RTL. These tools are the natural way to remove our hand-written obligations.

\smallskip
\noindent
\textbf{Pre-silicon fuzzing.} Geier et
al.~\cite{geier2025coverageguidedpresiliconfuzzingopensource} fuzz open-source RISC-V
cores, generating programs and steering them toward parts of the design not yet
exercised. Each run is checked against a contract written in a formal model of the
instruction set.

\smallskip
\noindent
\textbf{How \papertitle\ differs.} Each tool above checks a \emph{fixed} design and reports whether it satisfies the contract; none changes the design. BRACE trades LeaVe's unbounded guarantee for a cheaper bounded check, and places that check inside a loop that changes the design. A Red Agent violation becomes an escalation to a named stage, the Blue Team revises the design, the revision is verified again with an iteration cap and a stagnation test guarantees that the loop ends. 

\subsection{Predictor, Multiplier and Cache Vulnerabilities}
\label{sec:known-channels}

Each obligation in Figure~\ref{fig:obligations} targets a documented vulnerability class. 
\begin{itemize}[leftmargin=*]
\item A branch predictor that indexes a shared, untagged table by low-order PC bits lets one
branch observe another's history through aliasing. Ac\i{}i\c{c}mez et
al.~\cite{aciicmez2007predicting} demonstrated this leakage on commercial processors. 
The violation in Section~\ref{sec:case-study-bp} is of
this class: our untagged table is indexed by \texttt{pc[5:2]}, so branches 64 bytes apart
share an entry.

\item
A multiplier whose latency depends on its operands leaks them through timing, and the Zkt extension~\cite{riscv_zkt} requires \allowbreak operand-independent latency.
LeaVe \allowbreak ~\cite{wang2023specverify} shows that an attacker observing instruction retirement
learns the operands of a variable-latency Ibex multiplier but not of a fixed-latency one,
and Iodine~\cite{iodine} reports the same for a floating-point multiplier with a fast path
for common operands. Our obligation in Section~\ref{sec:case-study-multiplier} also covers
a subtler case: a constant-time unit whose hazard logic releases a dependent instruction
early, for seeded negative control.

\item
Cache attacks evict a victim's line and time the resulting miss~\cite{Osvik2006,Yarom2014}.
The instruction-cache case in Section~\ref{sec:case-study-icache} is the transient
variant: a discarded fetch after a mispredicted branch performs the eviction, not any
architecturally visible instruction.
\end{itemize}
These attacks are known; our claim concerns the process. Under a performance goal, the
Blue Team produced the vulnerable predictor and fill finite state machine. For each, a
human supplied the obligation, the Red Agent found a violating execution, and the Blue Team 
repaired the design, with no human identifying the defect or writing the
fix.

\subsection{Present Framework: Scope and Limitations}
\label{sec:scope}

\medskip
\noindent
\textbf{Red Agent Team.} Our design implements a single Red Agent; however, a team of Red Agents remains for future work. These agents might include a physical-channel agent. 

\medskip
\noindent
\textbf{The software obligation.} A contract separates hardware and software guarantees. \papertitle\ currently focuses on hardware verification. A design passing every obligation therefore protects a program only if that program is contract-safe. For \ctseq\ this is the constant-time policy, which
existing tools establish per program: statically, by self-composition on a product program~\cite{almeida2016ctverif} or relational symbolic execution of the
binary~\cite{daniel2020binsecrel}, or dynamically, by comparing branch and memory-access
traces under different secrets~\cite{wichelmann2018microwalk}.
Spectector~\cite{guarnieri2020spectector} plays the same role for speculative contracts.

\medskip
\noindent
\textbf{Whole-processor contract satisfaction.} Each obligation names one module, or for the multiplier a unit and its pipeline, and the Red Agent checks each independently. Passing all of them does not establish \ctseq\ for the processor, and a leak due to the interaction of two individually compliant modules would not be found. \papertitle\ is only as effective as the human-written contracts. 

\medskip
\noindent
\textbf{Isolation across address spaces.} Because the threat model separates victim and
attacker only by program counter, we do not cover contexts that execute at the same
address, such as two processes running the same virtual address. A predictor tagged by PC
cannot tell them apart. Covering them would need a context identifier in the tag or a
predictor flush on every context switch. This design is beyond the scope of this paper.

\medskip
\noindent
\textbf{Physical channels.} Power and electromagnetic leakage are outside our observer models. Power contracts~\cite{bloem2022power} specify which value transitions and register interactions each instruction exposes to a power-analysis adversary~\cite{haring2024closing}. Checking such a contract needs gate-level evidence~\cite{coco}, not RTL simulation and model checking.

\medskip
\noindent
\textbf{Active adversaries.} Our obligations compare executions that differ only in a
secret, so a compliant design can still fall to fault attacks such as glitching, laser, or
memory disturbance~\cite{kim2014flipping}.

\label{sec:branch-predictor}

\subsection{BRACE: Human Interaction}
\label{sec:human}

BRACE is minimally supervised: a human decides what is built and what must stay secret, and answers questions when the flow reaches a decision it should not make alone. Before a run, the human writes the design objective and a contract for each module.
A run asks a person in four situations (Figure~\ref{fig:fullFlow}).
\begin{enumerate}
\item \emph{Specification review.} The human approves the Design Specification or returns it with feedback.
\item \emph{Trade-off review.} When a security repair removes a module's adaptive behavior or regresses its CPI beyond the threshold, a human decides whether the run continues. These are judgments, not capability failures.
\item \emph{Repair confirmation.} When the fast check accepts a repair but BMC finds a counterexample and Orchestrator re-escalates up to the maximum threshold then a human decides.
\item \emph{Removal confirmation.} When BMC cannot run because a repair removed its module, a human confirms the removal was deliberate (recorded as structural).
\end{enumerate}

\section{Case Study 1: The Branch Predictor}
\label{sec:case-study-bp}

The baseline is a 5-stage, single-issue, in-order RV32I pipeline. An LLM outside \papertitle\ supplied design goals to the Blue Team from the open-source RISC-V architectural definition. The human prompt asks to initiate the BRACE flow to build a 5-stage pipelined processor with Branch Prediction, Multiplier, Instruction and Data Caches. 
The baseline design integrates ten modules: the five stages, the four pipeline registers between them, and the register file. 
The core implements a subset of RV32I: \texttt{add}, \texttt{sub}, \texttt{and}, \texttt{or},
\texttt{xor}, \texttt{slt}, \texttt{addi}, \texttt{slli}, \texttt{srli}, \texttt{lw},
\texttt{sw}, and control-transfer instructions. 
Conditional branches are handled with a 2-bit branch predictor. A 16-entry predictor table maintains a 2-bit saturating counter whose values predict taken or not taken. A \texttt{predicted\_taken} bit travels with each branch to \texttt{mem\_stage}, which resolves it and, on a misprediction, redirects fetch and discards the wrong-path instructions. 

The following subsections trace dynamic branch prediction from the Design Specification Agent to the Red Agent's challenge, showing functional, security, and performance verification as three independent, sequential gates.

\subsection{A Functionally Verified Baseline}

The Verification Agent's final testbench passes all 154 directed checks and reaches 83.7\% line and 95.6\% functional coverage. Table~\ref{tab:directed-tests} summarizes what each confirms. The final RTL also matches the Spike reference simulator and a Python reference model on 300 random programs of 49 instructions. The design reaches the Red Agent functionally correct but unchecked for leaks.
\begin{table}[h]
\centering
\caption{Directed functional checks by category.}
\label{tab:directed-tests}
\footnotesize
\setlength{\tabcolsep}{3pt}
\begin{tabularx}{\columnwidth}{@{}c l >{\raggedright\arraybackslash}X r@{}}
\toprule
\# & Category & What it confirms & Checks \\
\midrule
1 & Multiplier & \texttt{mul}, \texttt{mulh}, \texttt{mulhsu}, \texttt{mulhu} return correct results on edge operands (zero, one, $-1$, min and max int, mixed signs, equal source registers, destination equal to a source); latency is a fixed 4 cycles; \texttt{x0} stays zero & 85 \\
\addlinespace
2 & Branches & Not-taken conditions (\texttt{bne}, \texttt{blt}, \texttt{bge}, \texttt{bltu}, \texttt{bgeu}); back-to-back branches; a mispredicted branch squashes younger instructions, including an in-flight multiply, and redirects; predictor loop; illegal funct3 never taken & 23 \\
\addlinespace
3 & ALU & \texttt{and}, \texttt{or}, \texttt{xor}, \texttt{sub}, \texttt{slli}, \texttt{srli} return correct results; unimplemented I-type operations fall back to \texttt{add}; high-numbered registers & 12 \\
\addlinespace
4 & Jumps & \texttt{jal}/\texttt{jalr} write pc+4, reach the right target, and do not execute the shadow instruction; high-PC jumps link correctly & 11 \\
\addlinespace
5 & Caches & D\$ tag variety, tag sweep and high address bits; load and store overlapping a D\$ miss; I\$ fill buffer & 10 \\
\addlinespace
6 & Reset & Reset clears the multiplier state and PC; reset mid-stream clears pending writebacks & 6 \\
\addlinespace
7 & Hazards & Forwarded operands at distance 1, 2, 3; load-use before a multiply & 4 \\
\addlinespace
8 & Memory & Misaligned reads return zero & 3 \\
\midrule
 & Total & & 154 \\
\bottomrule
\end{tabularx}
\end{table}

\subsection{Round One: Discovery via Fast Check}

The Red Agent's victim-and-probe differential test checks the predictor's \texttt{ctp} contract: an observer who cannot see a secret-dependent branch must not learn its outcome by watching a public branch that shares its predictor entry. In the baseline, the predictor is indexed by \texttt{pc[5:2]}, so any two branches 64 bytes apart share an entry.

The fast check builds a victim program with a secret-dependent branch, followed 64 bytes later by a fixed public probe branch. It is run once for each secret value, for every victim and probe pair across the six conditional branches. \papertitle\ instruments the design to record whether a misprediction redirect resolves just after the probe's own address is fetched, separating the probe's misprediction from the victim's. A pair is a violation when the probe mispredicts for one secret value and not the other. This fast-tier result (Section~\ref{sec:self-composition-bmc}) is reported as \textsc{confirmed\_violation} and escalated to the RTL Coding Agent.

\subsection{Round Two: BMC Rejects Fix}

The Blue Team came back with a masked design where every branch reaching \texttt{mem\_stage} is now redirected to its architecturally correct next PC regardless of prediction. A correctly predicted branch pays the same flush as a mispredicted one. This masks the timing difference at its observation point and leaves the module that carries the secret unchanged. The fast tier re-ran and found no violation which triggered the bounded model check (Section~\ref{sec:self-composition-bmc}) shown in Figure~\ref{fig:self-composition}. The BMC found a counterexample: an index and a pair of secrets for which the two copies' predicted-taken bits diverge. The flush timing had been equalized, but the untagged table that unrelated branches alias onto still carried the secret, so any later change that let the prediction reach timing again would reopen the channel. Because the repair left \texttt{branch\_predict\_buffer} unchanged, the Orchestrator re-escalated automatically to RTL Coding with BMC's counterexample and the statement that the leak lies in that module.

\subsection{Round Three: Replace Dynamic with BTFN}
The Orchestrator re-escalated to the Blue Team automatically with the counterexample attached. The next candidate removed the stateful table and its update path and replaced dynamic prediction with a \textit{static} backward-taken, forward-not-taken (BTFN) rule computed from the sign of the branch's own immediate. The prediction is now a function of the fetched instruction word alone, which is public, so no state remains through which one branch's outcome can reach another's prediction. The fast tier reported no violation. The BMC tier could not run because the module it self-composes no longer exists, which \papertitle\ distinguishes from a tooling failure. The design was then re-verified functionally with the reference model, the RTL, and Spike on 300 fresh random programs.

This round closes the leak by removing the predictor's ability to learn, a loss the Performance Agent catches (Section~\ref{sec:bp-metrics}). The loop escalates back to the Blue Team with the measured loss and no suggested remedy.

\subsection{Round Four: Performance Gate Finds the Tagged Predictor}
\label{sec:bp-metrics}

The Performance Agent measured branch prediction accuracy and CPI for the three predictor configurations that the escalation history produced as shown in Table~\ref{tab:branch-metric}. The overall effect on the CPI is mild, while the accuracy suffers when the dynamic vulnerable predictor is replaced by the static BTFN. In addition to the CoreMark and BEEBS Benchmarks, the Performance Agent created a custom Predictor Stress benchmark that isolates branching patterns a decent predictor should be able to exploit for improved prediction accuracy. Table~\ref{tab:predictor-stress} shows the results. Clearly the accuracy drops significantly: BTFN predicts only about 12\% of learnable branches correctly, against about 88\% for the dynamic predictor, while taking about 16\% more cycles. 

The Performance Agent reports the performance threshold violation to the Orchestrator. The Orchestrator 
gives the Blue Team the observed timing difference and no remedy. In response the Blue Team produced a 
Tagged predictor whose 16 entries each hold a valid bit and a full upper-PC tag (\texttt{pc[31:6]}). A lookup 
uses the counter only on a valid entry and otherwise predicts statically.

The Red Agent ran the fast tier and BMC checks on the new Tagged design. The fast tier found no violation on all 36 pairs. In the BMC check SymbiYosys with Boolector caught two insecure Tagged variants requiring more iterations with the Blue Agents. The last Tagged predictor design passed the BMC harness at depth 8 in 18 seconds. Depth 8 suffices because any update from another branch replaces the tag and resets the counter, so a secret-dependent counter can only sit in the victim's entry.

The Performance Agent reran the benchmarks on the Tagged design whose results are in Tables~\ref{tab:branch-metric} 
and~\ref{tab:predictor-stress}. Where two branches share an entry and go the same way, it costs 20.5\% more cycles than the vulnerable case. Where they go opposite ways, it avoids the 11\% penalty. On ordinary workloads its
CPI stays close to the original CPI of the vulnerable predictor. The flow produced a new secure predictor with less than 1\% performance loss.

\begin{table}[!ht]
\centering
\caption{Stress Benchmark on the predictor: accuracy and
cycles for each learnable phase (128 iterations each).}
\label{tab:predictor-stress}
\small
\begin{tabular}{@{}lrrr@{}}
\toprule
Phase & Vulnerable & BTFN & Tagged \\
\midrule
\multicolumn{4}{@{}l}{\emph{Accuracy (\%)}} \\
Biased forward branch (\texttt{bne})              & 86.7 & 12.5 & 86.7 \\
Short loop exit (\texttt{bne})                    & 88.2 & 11.1 & 88.9 \\
Forward bounds check (\texttt{bge}/\texttt{bltu}) & 87.1 & 12.5 & 86.3 \\
Do-while exit (\texttt{blt})                      & 88.2 & 11.1 & 88.9 \\
\midrule
\multicolumn{4}{@{}l}{\emph{Cycles}} \\
Biased forward branch (\texttt{bne})              & 1153 & 1326 & 1151 \\
Short loop exit (\texttt{bne})                    & 1275 & 1494 & 1270 \\
Forward bounds check (\texttt{bge}/\texttt{bltu}) & 1480 & 1734 & 1482 \\
Do-while exit (\texttt{blt})                      & 1403 & 1622 & 1398 \\
\midrule
Meets the obligation (Red Agent)                  & \xmark & \cmark & \cmark \\
Meets the performance gate threshold         & \cmark & \xmark & \cmark \\
\bottomrule
\end{tabular}
\end{table}

\begin{table*}[!ht]
\centering
\caption{Branch performance reported by the Performance Agent on the predictor with dynamic Vulnerable (baseline), static BTFN,
and Tagged predictors. One microbenchmark run per branch type.}
\label{tab:branch-metric}
\small
\setlength{\tabcolsep}{4pt}
\renewcommand{\arraystretch}{1.15}
\resizebox{\textwidth}{!}{%
\begin{tabular}{@{}lrrrrrrrrr|rrr|rrr@{}}
\toprule
 & & \multicolumn{7}{c}{\# of Conditional branches} & & \multicolumn{3}{c}{Correctly predicted (\%)} & \multicolumn{3}{c}{CPI} \\
\cmidrule(lr){3-9}\cmidrule(lr){11-13}\cmidrule(l){14-16}
Benchmark & \#inst. & branches & beq & bne & blt & bge & bltu & bgeu & Taken (\%) & Vulnerable & BTFN & Tagged & Vulnerable & BTFN & Tagged \\
\midrule
Branch microbench (\texttt{beq}, \texttt{bge}, \texttt{bgeu})   & 5{,}533 & 708 & 708 & 0 & 0 & 708 & 0 & 708 & 5.9 & 95.6 & 94.1 & 95.8 & 2.52 & 2.53 & 2.52 \\
Branch microbench (\texttt{bne}, \texttt{blt}, \texttt{bltu})   & 4{,}956 & 708 & 0 & 708 & 708 & 0 & 708 & 0 & 96.0 & 95.3 & 94.1 & 95.8 & 2.53 & 2.54 & 2.53 \\
Balanced branch mix & 3{,}458 & 900 & 260 & 128 & 128 & 128 & 128 & 128 & 53.9 & 58.8 & 46.1 & 58.8 & 2.42 & 2.49 & 2.42 \\ \midrule
Linked-list find/reverse & 1{,}685 & 280 & 272 & 8 & 0 & 0 & 0 & 0 & 8.2 & 93.6 & 93.9 & 93.9 & 2.55 & 2.55 & 2.55 \\
CoreMark state machine & 7{,}734 & 1{,}049 & 642 & 407 & 0 & 0 & 0 & 0 & 57.7 & 68.1 & 62.2 & 66.3 & 11.78 & 11.81 & 11.79 \\
BEEBS qsort & 639 & 65 & 2 & 0 & 30 & 33 & 0 & 0 & 24.6 & 67.7 & 75.4 & 73.8 & 12.03 & 12.00 & 12.01 \\
BEEBS median & 606 & 51 & 0 & 0 & 17 & 34 & 0 & 0 & 51.0 & \textbf{54.9} & \textbf{47.1} & \textbf{52.9} & 20.01 & 20.03 & 20.01 \\
\bottomrule
\end{tabular}}
\end{table*}

\section{Case Study 2: Securing A Multiplier}
\label{sec:case-study-multiplier}

A second contract covers a multiplier module that forces fixed latency. The design goal asks the Blue Team to add the RISC-V \texttt{Zmmul} instructions (\texttt{mul}, \texttt{mulh}, \texttt{mulhsu}, \texttt{mulhu}) as a fixed four-cycle unit in EX, using the adder-tree multiplier of~\cite{patterson2017riscv}. A dependent instruction stalls until the product is ready.

\medskip
\noindent
\textbf{The contract.} A fixed-latency multiplier is constant time by construction, so a contract on the module alone would be trivially satisfied. The risk is in the stall, forwarding, and release logic around it, which could take a data-dependent shortcut. The contract therefore follows the Zkt requirement that latency not depend on operand values~\cite{riscv_zkt} against an attacker who observes when each instruction retires~\cite{wang2023specverify}. This means that two executions that differ only in multiply operands must retire every instruction on the same cycle.

\medskip
\noindent
\textbf{How it is checked.} The fast tier runs a victim multiply on operands that a shortcut would treat specially (0, 1, a small value, and \allowbreak \texttt{0xFFFFFFFF}), followed by an instruction that reads the product, and compares retirement cycles. The BMC tier has two levels. At the module level, two multiplier copies on independent operands must finish in the same cycle. At the pipeline level, two processor copies differ in one operand register, and every stall and flush signal and the fetch address must match on every cycle.

\medskip
\noindent
\textbf{Negative controls.} \papertitle\ seeds two variants: a multiplier that finishes in one cycle when an operand is 0 or 1, and a fixed four-cycle multiplier whose hazard logic releases a dependent instruction early when the product is zero. The second leaks only in the pipeline, which a module-level check cannot see.

\medskip
\noindent
\textbf{Result.} Verification passed after two rounds, and the design matched the reference model and Spike on 300 random programs. The fast tier found no violation, and BMC found no counterexample at depth 16 on the module or depth 366 on the pipeline. Both controls were caught (Table~\ref{tab:mul-contract}). 

\begin{table}[ht!]
\centering
\small
\setlength{\tabcolsep}{3pt}
\caption{Multiplier contract results (\xmark: violation; \cmark: none).}
\label{tab:mul-contract}
\begin{tabular}{@{}lccc@{}}
\toprule
Design & Fast & Module BMC & Pipeline BMC \\
\midrule
Early exit (control) & \xmark & \xmark & \xmark \\
Early release (control) & \xmark & \cmark & \xmark \\
Fixed 4-cycle (Blue Team) & \cmark & \cmark & \cmark \\
\bottomrule
\end{tabular}
\end{table}

\section{Case Study 3: I and D Cache Security}
\label{sec:case-study-icache}

A further contract covers the instruction cache's fill finite state machine (FSM). The data cache's safety proof rests on branch resolution and D\$ access in the next instruction sharing the same cycle. So speculative loads are flushed before any D\$ access can take place in our target architecture. Fetch is different: IF happens before a branch resolves. Therefore a wrong-path fetch happens on every misprediction. This is why I\$, unlike D\$, has an \texttt{abort\_i} port. The original fill FSM clears a line's \texttt{valid} bit as soon as a miss began before the fill was known to finish, and \texttt{abort\_i} could stop a fill but not undo that invalidation. 

A fast check catches this leak directly. It runs a matched pair of programs on a probe-instrumented build of the RTL. In one, a victim guaranteed to mispredict, a forward always-taken branch or a \texttt{jalr} whose target is always resolved in MEM, sends a wrong-path fetch to the index of a line the program primed earlier; in the other, the wrong-path fetch goes elsewhere. A violation is a miss when the primed line is fetched again in the first program only. 
\begin{wraptable}{r}{0.5\textwidth}
  \centering
  \caption{Data cache: CPI across three benchmark workloads, I\$-only vs.\ I\$+D\$. 
  }
  \label{tab:dcache-workloads}
  \footnotesize
  \begin{tabular}{@{}lccc@{}}
    \toprule
    Configuration & CoreMark FSM & qsort & median \\
    \midrule
        I\$ only   & 27.85 & 12.50 & 19.79 \\
        I\$ + D\$  & 27.85 & 11.27 & 18.55 \\
    \bottomrule
  \end{tabular}
\end{wraptable}
In round one the Red Agent confirmed the violation with both victims and escalated to RTL 
Coding. RTL Coding repaired the FSM in one attempt by removing the two writes made when 
a fill starts, the invalidation and the early write of the first word, so a line changes 
only when a fill completes. It added its own assertion that starting a fill leaves the valid
bit unchanged, and it reported the repair as preserving the cache's behavior. The repaired 
design passed functional verification and differential testing against the reference model and Spike on
200 random programs. Moreover the Performance Agent measured improved CPI, and the Red 
Agent's re-check found no violation for either victim.
\begin{wraptable}{r}{0.5\textwidth}
  \centering
  \caption{Instruction cache: cycle counts and worst case slowdown from eviction.}
  \label{tab:icache}
  \begin{tabular}{@{}lrrr@{}}
    \toprule
    Condition & Vulnerable & Fixed & Speedup \\
    \midrule
    No-conflict & 1868 & 1868 & 1.00 \\
    Conflict    & 3407 & 1868 & 1.82  \\
    \bottomrule
  \end{tabular}
\end{wraptable}
Since the fix not only eliminated the leakage, but also removed write operations, the performance actually improved over the vulnerable design. Table~\ref{tab:icache} shows the best case performance of the fixed design: a constructed program that evicts on every iteration takes 3,407 cycles on the vulnerable design and 1,868 on the fixed one, about a 1.82 times speedup. Table~\ref{tab:dcache-workloads} shows the result with and without the data cache added. The state machine is unchanged at 27.85, qsort improves from 12.50 to 11.27, and median from 19.79 to 18.55 cycles per instruction.

\section{Contracts for the Case Studies}
Table~\ref{tab:contracts} lists the formal part of the contract the human wrote for each module, in the form used in Section~\ref{sec:contract-look}. Each contract names a secret $S$, the public inputs $P$, and an observation point $O$, and its obligation is Equation~\eqref{eq:local-obligation}. The data cache has no two-run obligation. Its contract rests on one premise, that branches resolve in MEM, the stage that accesses the cache, so no squashed instruction reaches it. The Red Agent checks that premise on the RTL.
\begin{table*}[!th]
\centering
\caption{Formal part of the contract for each case study. $S$: secret; $P$: public input; $O$: observation point.}
\label{tab:contracts}
\footnotesize
\renewcommand{\arraystretch}{1.1}
\begin{tabular}{@{}p{1.8cm} p{5cm} p{5cm} p{4.6cm}@{}}
\toprule
 & \textbf{Branch predictor} (ctp) & \textbf{Multiplier} (ctm) & \textbf{Instruction cache} (cti) \\
\midrule
\multicolumn{4}{@{}l}{\textit{What the contract covers}} \\
\cmidrule(r){1-4}
Module & \texttt{branch\_predict\_buffer}, the predictor table & \texttt{zmmul\_mult4} and the stall and release logic around it & \texttt{icache} fill FSM \\
Execution mode & \texttt{seq}, reduced from pipeline's \texttt{spec} mode by structural argument about the table's read/write ports & \texttt{seq}, since the core is in-order and single-issue & \texttt{spec} with a window of three stages, because a fetch precedes branch resolution \\
Attacker observes & Whether its own branches mispredict, which costs a 3-cycle flush & The cycle on which each instruction retires & Whether each of its architectural fetches hits or misses \\
Channel type & Timing, through shared state: flush of 0 or 3 cycles that depends on counter shared by unrelated branches & Timing, through latency: an operand-dependent completion or release cycle, with no shared state & Timing, through shared state: a hit or miss that depends on a line evicted by a squashed fetch \\
\midrule
\multicolumn{4}{@{}l}{\textit{What the obligation says}} \\
\cmidrule(r){1-4}
Secret $S$ & The direction of a victim branch & The values of the multiply operands & The address of a squashed wrong-path fetch \\
Public $P$ & The victim's PC and all other lookups & The program and all other state & The architectural instruction sequence \\
Observation $O$ & The prediction returned for any PC other than the victim's & Retirement cycle of every instruction; for BMC, also done cycle, stall, flush, and fetch address & Hit or miss of every architectural fetch \\
Obligation & $O$ is independent of $S$ on every cycle & Two executions that differ only in multiply operands retire every instruction on the same cycle & $O$ is independent of $S$ on every cycle \\
Leak class & Control transmitter through shared, untagged state & Operand-dependent latency & Control transmitter through shared cache-line state \\
\midrule
\multicolumn{4}{@{}l}{\textit{How the Red Agent checks it}} \\
\cmidrule(r){1-4}
Fast check & Victim and probe, 64 to 1,024 bytes apart, for each of the six branches & Secret operands 0, 1, a small value, and \texttt{0xFFFFFFFF}, with a dependent instruction after the multiply & Matched program pair in which a mispredicted branch sends a wrong-path fetch to a primed line's index, or elsewhere \\
BMC check & Self-composition of the table & Module level and pipeline level & None; fast check only \\
\bottomrule
\end{tabular}
\end{table*}

\section{Implementation Results}
\label{sec:implementation_results}

The Agentic Framework was built using LangGraph with an LLM backend using Claude Sonnet 5 and promotion model Claude Opus 5. Table \ref{tab:cost} details the cost and time for each experiment. LLM is the sum of call latencies; wall is first to last LLM call. The cost was extrapolated from the cost per hour of the logged runs, and time summed from file timestamps across the stage-by-stage build. Baseline build is an estimated cost based on API payments. 
\begin{table}[!h]
\centering
\caption{Estimated Cost and time of the flow.}
\label{tab:cost}
\begin{tabular*}{\columnwidth}{@{\extracolsep{\fill}}lrrrr@{}}
\toprule
Experiment & Calls & Cost (\$) & LLM (h) & Wall (h) \\
\midrule
RV32I baseline build & n/a & 45 & 15 & 15.5 \\
Predictor (Section~\ref{sec:case-study-bp}) & 17 & 9.99 & 2.1 & 3.2 \\
Multiplier (Section~\ref{sec:case-study-multiplier}) & 13 & 8.68 & 2.0 & 2.1 \\
Caches (Section~\ref{sec:case-study-icache}) & 6 & 4.06 & 1.1 & 2.3 \\
\midrule
Total & 36 & 67.73 & 20.2 & 23.1 \\
\bottomrule
\end{tabular*}
\end{table}

The build of the baseline 5-stage RISC-V architecture took around 15 hours with bulk of the time taken by simulations, verifications and re-verifications after fixes of small bugs encountered during the design stages. For instance, the final toggle and functional coverage tests found and fixed 2 bugs. This process alone took close to 4 hours. The contract checks and fixes of found leakages on the branch predictor, multiplier and cache modules took less time. The overall secured RISC-V architecture came together just under 24 hours. Note that the total cost of \$67.73 reported here for this proof-of-concept architecture may rise substantially for a production ready design which would involve more comprehensive testing and increased security coverage for other types of leakages.

\section{Conclusion}

This paper presented \papertitle, a multi-agent EDA flow that narrows the human security expert's role in finding and fixing confidentiality leaks, and that performs this role during the design process instead of after it. We anticipate that moving finding and fixing earlier in the design has strong productivity value. A Blue Team of LLM agents generates and repairs the design, and a deterministic Red Agent challenges it with a fast victim-and-probe test confirmed by bounded model checking (BMC). The human supplies a design goal and a contract per module, and a deterministic Orchestrator gates each stage and escalates stalled loops to a stronger model or earlier agent before asking a human.

On a representative 5-stage RV32I pipeline, the Red Agent found a branch predictor leak that no functional test exposed, BMC found a leak that remained in a repair the fast check had accepted, and the performance metrics found that the next repair gave up learning, a problem a simple CPI comparison would have passed. The Blue Team then produced a tagged predictor that met both the contract and the metrics. Seeded leaking variants showed that the Red Agent's passing result on a fixed four-cycle multiplier was not vacuous, because the check rejected both variants. An instruction-cache leak from a squashed fetch was repaired in one attempt at no CPI cost, and a structural argument covered the data cache.

Three limits bound these results. The framework reaches only as far as the contracts a human supplies, BMC establishes a property only where its depth covers every behavior that could expose the secret, and physical channels and active adversaries remain outside the loop (Section~\ref{sec:scope}). Within these limits, making confidentiality an independently gated stage of an agentic EDA flow produced hardened designs with no human identifying the defect or writing the repair.

\newpage
\bibliographystyle{acm}
\bibliography{brace}

\section{Ethical Considerations}

This work is defensive. BRACE checks designs that we generate against confidentiality contracts, so leaks are found and repaired before a chip exists. The leaks it reports belong to known vulnerability classes (Section~\ref{sec:known-channels}), and the victim-and-probe programs run only on simulated RTL, never on deployed hardware or third-party systems. The Red Agent only checks the contracts that the human writes.

A reader could mistake a passing result for a guarantee. We state that a bounded model check proves nothing beyond its depth, that the contracts are local and confidentiality-only, and that physical channels, fault attacks, and software obligations are outside the loop (Section~\ref{sec:scope}). BRACE supports a human security expert and does not replace one. Because LLM agents can write incorrect RTL, every design passes simulation, differential testing, and the Red Agent, and every automatic decision is logged. This work involves no human subjects or personal data, and our benchmarks are public.

\section{Agent Summary}\label{app:agents}
Table~\ref{tab:agents} summarizes every agent in the BRACE flow: its role, the tools
behind its output, and the stages it escalates to. The Performance Agent does not
propose an escalation itself. The Orchestrator escalates to RTL Coding when measured
CPI regresses beyond the threshold (Section~\ref{sec:escalation}).

\begin{table*}[h]
\centering
\caption{Summary of all agent characteristics in the BRACE flow.}
\label{tab:agents}
\footnotesize
\setlength{\tabcolsep}{4pt}
\begin{tabularx}{\textwidth}{@{}l >{\raggedright\arraybackslash}X >{\raggedright\arraybackslash}X >{\raggedright\arraybackslash}p{0.17\textwidth}@{}}
\toprule
Agent & Role / Responsibility & Tools & Escalates To \\
\midrule
\multicolumn{4}{@{}l}{\textit{Blue Team}} \\
Design Specification & Translates the design goal into a formal specification; resolves any escalation itself via a flagged assumption. Assumptions are reported to the human. & None (human-gated). & Human \\
Microarchitecture & Produces the microarchitecture, including a Hazard and Forwarding Contract (hazard classes, detection, resolution, stall/flush semantics). & None (LLM judgment only). & Design Specification \\
RTL Planning & Produces a pseudocode-level plan per functional block from the approved microarchitecture; supports component-scoped runs (one piece of the design at a time). & None (LLM judgment only). & Microarchitecture \\
RTL Coding & Generates SystemVerilog from the plan; self-corrects via iterative lint feedback; embeds structural self-consistency assertions; on security fixes, also checks performance regression. & Verilator lint; frozen-module check against the verified baseline; CPI regression check vs.\ the pre-repair baseline (security fixes only). & RTL Planning \\
Verification & Generates a custom testbench from the RTL, design specification, microarchitecture, and RTL plan; self-corrects on build failures and closes real line, toggle, and functional coverage gaps with added stimulus. & Verilator compile and simulation; line, toggle, and functional coverage; LLM-authored directed tests (Table~\ref{tab:directed-tests}); continuous Spike regression check (vs.\ the golden design). & RTL Coding, Microarchitecture, Design Specification \\
Performance & Measures CPI across checked-in RTL configurations (e.g.\ predictor fixed vs.\ vulnerable) to quantify performance cost. & Verilator compile and simulation: BEEBS qsort and median; CoreMark state machine and list. & RTL Coding (directed by the Orchestrator) \\
Physical Design & Runs synthesis through layout (timing and power estimation, place-and-route, parasitic extraction, final timing and power) against the sky130hd PDK. & Yosys, OpenSTA, OpenROAD, OpenRCX (pass/fail from tool exit codes and parsed reports). & RTL Coding, Microarchitecture, Design Specification \\
\midrule
\multicolumn{4}{@{}l}{\textit{Red Agent}} \\
RTL Red Agent & Checks the design against human-authored contracts by running the constructions each contract declares, via victim-and-probe differential testing. & Victim-and-probe simulation; self-composition bounded model checking (SymbiYosys with Boolector) for the predictor and multiplier contracts. & RTL Coding \\
\bottomrule
\end{tabularx}
\end{table*}
\clearpage

\end{document}